\documentclass[a4paper,aps,pra,superscriptaddress,amsfonts,amsmath,amssymb,floatfix]{revtex4-2}

\date{\today}
\usepackage[
  colorlinks,
  citecolor=blue,
  linkcolor=blue,
  urlcolor=blue
]{hyperref}
\usepackage{graphicx,epstopdf,bm}
\usepackage{braket}
\usepackage{blindtext}
\usepackage{enumitem}
\usepackage[capitalize]{cleveref}
\usepackage{xcolor}
\usepackage[all]{hypcap}
\usepackage{cleveref}
\usepackage{amssymb}
\usepackage{xcolor}
\newcommand{\Imag}{\operatorname{Im}}
\newcommand{\Real}{\operatorname{Re}}
\newcommand{\Tr}{\operatorname{Tr}}

\newcommand{\cI}{\mathcal{I}}
\newcommand{\cL}{\mathcal{L}}

\newcommand{\ii}{\mathrm{i}}
\begin{document}
\title{Attainable Quantum Speed Limit Based on Frobenius-Norm Imaginarity}
\author{Hai-qing Zhao } 
\address{ School of Science, Dalian jiaotong University, Dalian, 116028, P. R. China}
\author{ Chang-shui Yu}
\email{ycs@dlut.edu.cn}
% Affiliations / Addresses (Add [1] after \address if there is only one affiliation.)

\address{ School of Physics, Dalian University of Technology, Dalian 116024, P.R. China}

	\begin{abstract}{ The quantum speed limit (QSL) is a fundamental concept in quantum mechanics that sets a bound on the time required for quantum evolution. The attainability of QSL remains a challenging open problem, particularly for high-dimensional systems, as it depends on the underlying dynamics and the structure of the state space, with different interpretations existing in the literature. Here, we derive an attainable speed limit governing the variation of quantum Frobenius-norm imaginarity. For arbitrary finite-dimensional initial states, we construct finite-time attainable unitary trajectories that monotonically raise imaginarity to its unitarily permitted maximum or reduce imaginarity down to zero. We further demonstrate that pure-dephasing dynamics constitute a {non-unitary} trajectory along which imaginarity asymptotically decays toward zero. Exact saturation of this bound is illustrated via pure-dephasing processes and two-qubit unitary protocols, including evolution passing through intermediate stationary states. These results establish the constructive attainability of imaginarity generation and erasure, going beyond merely providing a formal lower bound on the evolution time for these processes.}

	\end{abstract}

% Keywords
%\keyword{quantum imaginarity; quantum speed limit; attainability } 

\maketitle

\section{Introduction}

Quantum speed limits (QSLs) give the bound on the time required for quantum
evolution in terms of dynamical quantities. QSLs have potential applications in many scenarios such as quantum computation, communication, metrology,
thermodynamics, and control
\cite{frey2016quantum,Deffner_2017}. 

Since
Mandelstam--Tamm (MT) and Margolus--Levitin (ML) bounds were established on evolution between orthogonal states
\cite{Mandelstam1991,MARGOLUS,PhysRevLett.103.160502},
QSLs have been developed in different aspects including  nonorthogonal-state evolution
\cite{fleming1973unitarity,uffink1993rate,Deffner_2013,
PhysRevResearch.5.043234,zhang2018quantum,zhang2023quantum,
PhysRevLett.91.180403},
mixed-state evolution
\cite{PhysRevLett.120.060409,Huang_2022,
PhysRevA.67.052109,PhysRevA.98.042132},
evolution with time-dependent Hamiltonian
\cite{PhysRevLett.65.1697,mmzc-fyr9},
non-unitary evolution
\cite{PhysRevLett.110.050402,PhysRevLett.111.010402,Campaioli2019tightrobust,PhysRevA.95.022115,PhysRevLett.110.050403,mai2023tight,
PhysRevA.108.012204,srivastav2025family,xuan2025quantum,
liu2023initial},
and even classical evolution
\cite{PhysRevLett.120.070402,PhysRevLett.120.070401}.
In particular, considering the important role of quantum resources/features in quantum information processing tasks (QIPTs), how rapidly a specified quantum resource \cite{Campaioli_2022, ChitambarGour2019} can
be generated or removed in QIPTs becomes a quite vital question. Recently, QSL of different quantum resources including entanglement
\cite{PhysRevA.91.022102,Zander_2007,PhysRevA.78.042305,
doi:10.1142/S0217732325500701,pandey2023speed},
coherence
\cite{MONDAL2016689,PhysRevA.93.052331,mai2024,
PhysRevA.102.053716,PhysRevResearch.2.023125},
and other dynamical and information-theoretic quantities
\cite{ghr4-d2vb,mohan2022quantum,PhysRevA.104.042202,
PhysRevLett.109.233601,
sun2015quantum,PhysRevA.89.012307,
PhysRevResearch.6.013317,PhysRevA.103.062204,
Hou_2015,PhysRevA.95.052104,
hasegawa2023unifying,nicholson2020time},
rather than the distinguishability of complete states, has attracted increasing  {interest}. However, most efforts focus on the lower bound on the evolution time.  { Strictly speaking, a QSL is physically meaningful only insofar as it is tight, because the unsaturated bound reflects the looseness of the covered inequalities, rather than a genuine constraint imposed by the dynamics. The saturation conditions also characterize the fastest allowed trajectory and the resources required to approach it, serving as a benchmark for quantum control, state preparation, and other operational tasks.}

 The attainability was early addressed on the MT and ML bounds \cite{Mandelstam1991,MARGOLUS,PhysRevLett.103.160502}. It is shown that given a Hamiltonian, a pair of orthogonal states exist to achieve the bound, and 
given a pair of orthogonal states, a Hamiltonian exists to achieve the bound. In other words, only one pair of states achieving the QSL bound is not enough for the attainability.  Therefore, even though the attainability of QSL in many important unitary and non-unitary settings in different perspectives 
\cite{PhysRevLett.120.060409,
Campaioli2019tightrobust,mai2023tight,mai2024,mai2025,maiquantum} has been considered, the attainability of QSL remains hard to solve. Geometrically, QSLs depend on different choices of distance and speed including the measure of quantum resource if resource QSL considered, which  not only lead to the bounds adapted to different physical settings, but also directly determine the different difficulties to deal with the attainability
\cite{PhysRevA.72.042331,PhysRevX.6.021031,
PhysRevLett.120.060409,Campaioli2019tightrobust,mai2023tight,mai2024,mai2025,maiquantum}.
In particular, the attainability  \ { for any given a (high-dimensional) state} remains a challenging problem. 

In this paper, we present an attainable QSL based on the generation and degradation of quantum imaginarity \cite{HickeyGour2018,Wu2021Operational,Wu2021Quantification}. We solve this attainability problem for arbitrary finite-dimensional initial
states under general time-dependent Hamiltonian by selecting the Frobenious norm to  \ {quantitatively} characterize imaginarity. We prove that for any initial state one can always find the unitary dynamics driving the system to evolve along the geodesic with the imaginarity monotonically increasing or decreasing to any allowable value including its unitary maximum or zero, and the dephasing (non-unitary) dynamics evolving along the geodesic with the imaginarity monotonically decreasing even asymptotically to zero. We additionally demonstrate
saturation in pure dephasing and present a two-qubit example
in which increasing and decreasing unitary paths start from
the same state with nonzero imaginarity and pass through
non-optimal stationary points before reaching their respective
extrema. These results establish constructive attainability
for the generation and removal of this Frobenius-norm imaginarity. The paper is organized as follows. We first introduce the Frobenius-norm imaginarity and its properties, especially prove the unitary maximum for a given density matrix. Next we explicitly derive the imaginarity QSL and present the saturation condition. Then we prove the attainability of the QSL under the unitary and non-unitary dynamics. And then we give the concrete examples to demonstrate the attainability. Finally, we give the conclusion and discussion.

\section{The Frobenius-norm imaginarity}

Imaginarity quantifies the departure of a quantum state from
reality in a fixed reference basis. In resource theory it takes
real density matrices as free states and characterizes
transformations under real operations.
Operational studies have related imaginarity with state
conversion, distillation, and quantum-state discrimination
\cite{HickeyGour2018,Wu2021Operational,Wu2021Quantification}.
More recently, the dynamical aspects have been investigated
through resource erasure and the quantification of quantum
operations
\cite{Shi2025Erasing,WuWu2025Operations}.
Imaginarity-based QSLs have also been derived using relative
entropy, trace distance, and geometric imaginarity, including
applications to dephasing and dissipative evolution
\cite{xuan2025quantum}, which shows the attainability in quite limited cases.

Now we would like to introduce the imaginarity based on the Frobenius norm. Considering a $d$-dimensional density matrix $\rho$ spanned by the orthonormal basis $\left\vert j\right\rangle_{j=1}^{d}$, the imaginarity of $\rho$ in the basis is defined as
\begin{equation}
\cI_{F}(\rho) =\frac{1}{4}\left\Vert \rho-\rho^*\right\Vert_F^2=\left\Vert \Imag(\rho)\right\Vert_F^2,
\end{equation}
where $\rho^{*}$ denotes the complex conjugate and $\left\Vert X\right\Vert_F=\Tr{XX^\dag}=\sum_{ij}\left\vert X_{ij}\right\vert^2$  denotes the Frobenius norm of $X$.
Note that the good measure of the imaginarity should satisfy series of conditions such as vanishing for real states, convexity and (strong) monotonicity under real completely positive and trace-preserving operations. The  \ {Frobenius-norm imaginary} doesn't satisfy the (strong) monotonicity. However, the Frobenius norm can effectively extract the contributions of the imaginary part of a density matrix, and in particular, it is invariant under real unitary operations and gives a relatively simple mathematical structure \cite{awasthi2026}. In addition, the Frobenius-norm imaginarity has other useful results given in the following rigorous form.

\textbf{Theorem 1.}- The maximal Frobenius-norm imaginarity for any state is $\frac{1}{2}$ independent of the state dimension $d$ and achieved by the state $\left\vert +\right\rangle=\frac{1}{\sqrt{2}}\left (\left\vert u\right\rangle+i\left\vert v\right\rangle \right )$ where $\left\vert u\right\rangle$ and $\left\vert v\right\rangle$ are two $d$-dimensional orthonormal real pure states. 

\textbf{Proof.} At first, one can rewrite $\cI_{F}(\rho)
=\frac{1}{2}\big(\Tr\rho^{2}-\Tr\rho\rho^{*}\big)$.  For density matrix $\rho$, we have $\Tr\rho\rho^{*}\geq 0$ which directly leads to  $\cI_{F}(\rho)
\leq\frac{1}{2}\Tr\rho^{2}\leq \frac{1}{2}\big(\Tr\rho\big)^{2}=\frac{1}{2}$. It is obvious that the inequalities are saturated if $\Tr\rho^2=1$ and $\Tr\rho\rho^*=0$, which means that $\rho=\left\vert \psi\right\rangle\left\langle\psi\right\vert$ is a pure state and $\left\vert\left\langle\psi^*\right\vert\left.\psi\right\rangle\right\vert=0$. Dividing $\left\vert \psi\right\rangle$ into the real and imaginary parts, one will immediately find $\left\vert \psi\right\rangle=\left\vert +\right\rangle$. In particular, one can find that any $\left\vert +\right\rangle=\frac{1}{d}\sum_{k=0}^{n-1} e^{ik\pi/d}\left\vert k\right\rangle$ has the same imaginarity $\frac{1}{2}$ for $d\geq 2$.\hfill$\square$

\textbf{Theorem 2.}-Given a state in the eigen-decomposition as $\rho=VDV^\dagger$, where $D=\operatorname{diag}(\lambda_1,\dots,\lambda_d)$ with $\lambda_k$ in decreasing order, and  $V$  is the unitary matrix with its columns  are the corresponding orthonormal eigenvectors, the imaginarity under any unitary transformation $U$ is bounded by
\begin{equation}0\leq\max_U\cI_F(U\rho U^\dag)\leq \frac{1}{2}\sum_{k=1}^{[ d/2]}\left(\lambda_k-\lambda_{d+1-k}\right)^2,\label{imgbound}\end{equation} 
where  $[d/2]$ is the minimal integer not less than $d/2$. The optimal unitary matrices for the lower and upper bounds are given by $U_{opt}^L=V^\dag$ and $U_{opt}^U=Y V^\dag$, respectively, with $Y^TY=P_R$ denoting the reversal permutation.

\textbf{Proof.} At first, it is trivial to see that in the representation of $\rho$ itself, the density matrix is diagonal, so the diagonal density matrix will have \textit{zero} imaginarity, which proves the lower bound.

Now let's turn to the upper bound.
For an arbitrary unitary $U$, let
$\rho'=U\rho U^\dagger$, then
\begin{eqnarray}
\cI_{F}(\rho')&=&\frac{1}{2}\left[\sum_{i=1}^d\lambda_i^2-\Tr(\rho'\rho'^*)\right]
= \frac{1}{2}\left[\sum_{i=1}^d\lambda_i^2-\Tr( WDW^TD)\right]\nonumber\\
&\leq& \frac{1}{2}\left[\sum_{i=1}^d\lambda_i^2-\sum_{i=1}^d\lambda_i\lambda_{d+1-i}\right]
\leq \frac{1}{2}\sum_{k=1}^{[d/2]}\left(\lambda_k-\lambda_{d+1-k}\right)^2\end{eqnarray}
with $W=V^TU^TUV$ being the optimal unitary matrix. Here the first inequality comes from that $\Tr WDW^TD$ is minimized if $WDW^T$ is diagonal with its diagonal entries reversal realignment of $D$, which means $U=YV^\dag$ and $Y^TY=P_d$ should be the 
reversal permutation. The proof is completed.\hfill$\square$

\section{The imaginarity QSL}

Now we consider a general time-continuous dynamics from the initial state $\rho_0$ as
\begin{equation}
\dot\rho^t = \cL_t(\rho^t), 
\end{equation}
where $\cL_t$ is the generator and not necessarily unitary. Suppose 
$
\Delta\cI_{F} = \cI_{F}(\rho^T)-\cI_{F}(\rho^0)
$ to denote the net change of imaginarity over an interval $[0,T]$.
Based on the reverse triangle inequality and the integral inequality, we obtain
\begin{eqnarray}
|\Delta\cI_{F}|
&=& \bigl|\|\Imag\rho^T\|_F^2-\|\Imag\rho^0\|_F^2\bigr|= \left|\int_0^T   
    \Tr
    \bigl[(\rho_t-\rho_t^*)\dot\rho_t\bigr]
    dt\right| \nonumber\\
&\leq&  \int_0^T
    \left|
    \Tr
    \bigl[(\rho_t-\rho_t^*)\cL_t(\rho^t)\bigr]
    \right|dt =T\bar{V},
\label{eq:tightchain}
\end{eqnarray}
where $\bar{V}$ denotes the imaginarity average speed defined by
\begin{equation}
\bar{V}
= \frac{1}{T}\int_0^T
    \left|
    \Tr
    \bigl[(\rho_t-\rho_t^*)\cL_t(\rho^t)\bigr]
    \right|dt.
\label{eq:Omega}
\end{equation}
Thus we arrive at the  trace-norm imaginarity QSL as
\begin{equation}
T \geq\frac{|\Delta\cI_{F}|}{\bar{V}}.
\label{eq:tightQSL}
\end{equation}
The QSL n Eq. (\ref{eq:tightQSL}) is achieved if and only if the inequality in Eq. (\ref{eq:tightchain}) is saturated, which  directly leads to the following observation.

\ {\textbf{Observation}.
    The QSL is saturated if $\dot\cI_F=\Tr (\rho_t-\rho_t^*)\dot\rho^t$ doesn't change its sign in evolution time.}

\section{Attainability of the imaginarity QSL}
\subsection{Non-Unitary Dynamics}
\label{sec:nonunitary}

We first establish the main attainability result for non-unitary dynamics, which holds unconditionally for arbitrary initial states.

\textbf{Theorem 3}.-
\label{thm:nonunitary}
Let $\rho^0$ be an arbitrary initial state, the purely dephasing dynamics at the interval $[0,T]$
\begin{equation}
\rho^t =\Delta\rho^{0} +\sum_{i\neq j}\lambda_{ij}(t)\rho^0_{ij} \left\vert i\right\rangle\left\langle j\right\vert
\label{eq:dephasing}
\end{equation}  saturates the QSL (\ref{eq:tightQSL}), where $\lambda_{ij}(t)$ is real monotonic decreasing function with $\lambda(0)=1$ and $\Delta(\cdot)$ denotes extracting the diagonal matrix.

\textbf{Proof.}
 Derivative of both sides of Eq. (\ref{eq:dephasing}) gives
\begin{equation}
\dot\rho^t = \sum_{i\neq j}\dot{\lambda}_{ij}(t)\rho_{ij}^0 \left\vert i\right\rangle\langle j\vert,\\
\label{eq:gen}
\end{equation}
\begin{equation}\rho^t-(\rho^t)^*=2i\sum_{i\neq j}\lambda_{ij}(t)\Imag\rho^0_{ij}\left\vert i\right\rangle\langle j\vert,\end{equation}
which further lead to
\begin{equation}
\dot\cI_F= 2\sum_{i\neq j}\dot{\lambda}_{ij}(t)\lambda_{ij}(t)(\Imag{\rho}_{ij}^0)^2 . \label{eq:Impath}
\end{equation}
Substituting Eq. (\ref{eq:Impath}) into Eq. (\ref{eq:tightQSL}), one will obtain
\begin{eqnarray}
    \bar{V}&=&\frac{2}{T}\int_0^T\left\vert \lambda_{ij}(t) \dot\lambda_{ij}(t)\right\vert \left\vert\Imag{\rho}^0_{ij}\right\vert^2 dt\nonumber\\
    &=&\sum_{i\neq j}\frac{1-|\lambda_{ij}(T)|^2}{T}\left\vert\Imag{\rho}_{ij}^0\right\vert^2,
\end{eqnarray}
where we used  $\lambda_{ij}(t)$ is a real monotone decreasing function with $\lambda_{ij}(0)=1$. In addition, from Eq. (\ref{eq:dephasing}) one can directly calculate the imaginarity change as
\begin{equation}
   \left\vert\Delta\cI_{F} \right\vert=\sum_{i\neq j}(1-|\lambda_{ij}(T)|^2)\left\vert\Imag\rho^0_{ij}\right\vert^2,
\end{equation}
which shows the QSL Eq. (\ref{eq:tightQSL}) is exactly saturated.

To give an explicit example, let's consider the purely dephasing dynamics of the state $\rho^0$ with the equal decay rate $\gamma$ for simplicity. The evolution of the state is given by $\rho_{m\neq n}(t)=\rho_{m\neq n}(0)e^{-\gamma t}$ and $\rho_{m=n}(t)=\rho_{m=n}(0)$. Such a dephasing dynamics can appear in the interaction picture. It is also present when we consider the dynamics in the degenerated space, or we can consider a particular engineered noise 
similar to Ref. \cite{PhysRevA.95.052104} to eliminate the free Hamiltonian and mimic
a purely dephasing dynamics.
Thus one can easily find that $\Imag\rho(t)=e^{-\gamma t}\Imag\rho_0$ and $\lambda(t)=e^{-\gamma t}$. It is obvious the dephasing dynamics saturates the QSL.\ { This is a quite general example  including the dephasing dynamics in multipartite dynamics and non-Markovian cases. Multipartite dynamics could be further divided into two cases: the global dephasing and the local dephasing. The global dephasing is algeraically the same as the single-party case, and the local dephasing will be demonstrated in  in the latter example. The non-Markovian dephasing can be realized by choosing the time-dependent decay rate such as \cite{breuer2002theory,mai2024}
\begin{equation}
\gamma_t = \omega_c \left(1 + \omega_c^2 t^2\right)^{-k/2} \Gamma(k) \sin\left[k \arctan(\omega_c t)\right],
\label{nonM}
\end{equation}
where $\omega_c$ is the cutoff frequency,  the exponent $k$ labels sub-Ohmic ($k<1$), Ohmic ($k=1$), and super-Ohmic ($k>1$) environments, and $\Gamma(\cdot)$  is the Gamma function. According to the Observation, one can always find the non-Markovian dephasing dynamics to attain the QSL time under proper conditions. In addition, with a free Hamiltonian, the attainability could be broken in the dephasing dynamics. But it depends on the competition between the generation and decay of the imaginarity. To sum up, there exist different details in the different dynamic process, but here we only show that the purely dephasing dynamics can saturate the QSL time.}

\subsection{Unitary Dynamics}
\label{sec:unitary}

We now turn to unitary evolution described by the von Neumann equation $\dot{\rho}=-i[H,\rho]$ with $H$ the Hamiltonian governing the dynamics and $\hbar=1$. In order to prove the attainability of unitary dynamics, we have to find a proper unitary process such that the imaginarity $\cI_F$ evolves monotonically based on the previous Observation.   Next, we will show that such a process can always be found.

\textbf{Theorem 4.-}
For every density matrix $\rho_0$, there exists finite-time
unitary evolutions such that the imaginarity of the system monotonically evolves to the upper and lower bounds defined in Theorem 2.

\textbf{Proof.} To prove the theorem, let's divide the proof into several steps.

\textit{Finite time to reach the stationary states.-}Let's consider a pure Hamiltonian $H$, based on the von Neumann equation $\dot{\rho}=-i[H,\rho]$, we have $\dot R=[H,X]$, $\dot X=-[H,R]$, where we write the density matrix 
 as $\rho = R + \ii X$ where $R=\Real{\rho}$ is symmetric and $X=\Imag{\rho}$ is skew symmetric. The evolution of the imaginarity can be given as \begin{eqnarray}
\frac{d}{dt}\cI_F(\rho_t)
&=&-2\Tr(X\dot X)
=2\mathrm{Tr}(X[H,R])  =2\mathrm{Tr}\left (H[R,X]\right)
\label{eq:rate-real-H}
\end{eqnarray}
with 
$K(\rho)=[R,X]$. Thus 
we choose $H=K$ and $H=-K$ yielding
\begin{equation}
\label{eq:unnormalized-rates}
\dot \cI_F=2\|K\|_F^2,\quad
\dot \cI_F=-2\|K\|_F^2,
\end{equation}
respectively, corresponding to the monotonically increasing and decreasing imaginarity. 
In particular, $[R,X]=0$ indicates the stationary case.
This is also the stationary condition on the full unitary orbit.
This stationary condition implies that the evolution speed of the imaginarity will approach zero when we take the Hamiltonian $H=\pm K$, which could lead the possibility of the infinite arrival time. Hence we can use the normalized Hamiltonian as
\begin{equation}
\label{eq:normal}
H_\pm(\rho)
=
\pm h\frac{K(\rho)}{\|K(\rho)\|_F},
 h>0.
\end{equation}
which ensures that  $H_+$ strictly increases imaginarity, whereas $H_-$
strictly decreases it, until a stationary state is reached.
In addition, the finite-length theorem \cite{absil2005convergence} for analytic gradient flows on compact analytic manifolds implies that this trajectory converges to a critical point $U_*$ and has finite total length $L<\infty$, so that the system subject to the normalized Hamiltonian
in Eq.~\eqref{eq:normal} reaches a stationary
state in finite time from any density matrix.

\textit{Unitary dynamics drive the system to escape the stationary states.-} When the system reaches the stationary state, i.e., $[R,X]=0$ is satisfied, we can always find a proper Hamiltonian control to force the system to proceed evolution.  Since $R$ is real symmetric, its eigenspaces
are invariant under the unitary transformation on $X$. Thus we can diagonalize the skew-symmetric matrix $X$ by real orthogonal unitary operations and finally get the
canonical form \cite{horn2012matrix} as
\begin{equation}
\label{eq:canonical-stationary}
\rho
=
\bigoplus_{k=1}^{p}
C(r_k,b_k)
\ \oplus\
\operatorname{diag}(s_1,\ldots,s_q),
\end{equation}
where
\begin{equation}
C(r,b)=
\begin{pmatrix}
r&-ib\\
ib&r
\end{pmatrix},
 \ \  b\geq 0.
\end{equation}
The two eigenvalues of $C(r,b)$ are $r+b$ and $r-b$,
and its imaginarity is $2b^2$.
The two eigenvalues of each block can form an interval
\begin{equation}
S=[r-b,r+b].
\end{equation}
The one-dimensional blocks are called singletons, which could include the
repeated eigenvalues. There exist such four cases that (1) one interval of one block is not contained by the other interval, (2) one singleton is outside of one interval, (3) there are two unequal singletons, and (4) there is at most one singleton which is contained in the minimal interval, and the intervals are nested within one another.
Next we will give three explicit operations which can convert the cases (1-3) to the case (4).

\textit{Operation I: re-pairing two non-nested intervals.}
Consider arbitrary two blocks as
$
\rho_0=C(r_1,b_1)\oplus C(r_2,b_2)
$,
we can take a Hamiltonian 
$
H_{\mathrm I}
=
\Omega
\begin{pmatrix}
0&I_2\\
I_2&0
\end{pmatrix}$ with $\Omega>0.
$
Thus the imaginarity after the evolution yields
\begin{equation}
\label{eq:operation-I-gain}
\cI_F(\rho_t)-\cI_F(\rho_0)
=
\left[(r_1-r_2)^2-(b_1-b_2)^2\right]
\sin^2(2\vartheta)
\end{equation}
with $\vartheta=\Omega t$.
If $|r_1-r_2|>|b_1-b_2|$, the intervals are not nested precisely. 
Under this condition, the imaginarity increases monotonically
for
$0\le t\le T_{\mathrm I}
=\frac{\pi}{4\Omega}$
with a strictly positive net gain.

At $T_{\mathrm I}$, define
$
r_\pm=r_1\pm r_2$,
$b_\pm=b_1\pm b_2$, and
$J=\begin{pmatrix}0&1\\-1&0\end{pmatrix}$, we can obtain
the real and imaginary parts as
\begin{equation}
R_*=\frac12
\begin{pmatrix}
r_+I_2&b_-J\\
-b_-J&r_+I_2
\end{pmatrix},
X_*=\frac12
\begin{pmatrix}
-b_+J&r_-I_2\\
-r_-I_2&-b_+J
\end{pmatrix},
\end{equation}
which commute. Hence we can use the real orthogonal matrix
\begin{equation}
O=\frac1{\sqrt2}
\begin{pmatrix}
I_2&I_2\\
-J&J
\end{pmatrix}
\end{equation}
to bring the state back to two canonical blocks 
$
O^T\rho_*O
=
C(\widetilde r_1,\widetilde b_1)
\oplus
C(\widetilde r_2,\widetilde b_2),
$
where
\begin{align}
\widetilde r_1&=\frac{r_++b_-}{2},
&
\widetilde b_1&=\frac{b_++r_-}{2},\\
\widetilde r_2&=\frac{r_+-b_-}{2},
&
\widetilde b_2&=\frac{b_+-r_-}{2}.
\end{align}
Thus the eigenvalue pairing changes from
$(r_1+b_1,r_1-b_1),
(r_2+b_2,r_2-b_2)$
to
$
\label{eq:repaired-eigenvalues}
(r_1+b_1,r_2-b_2),
(r_2+b_2,r_1-b_1),
$ which are precisely nested.

\textit{Operation II: direct exchange with an exterior singleton.}
Consider one block and one singleton as $
\rho_0=C(r,b)\oplus q,
|r-q|>b$, one can define
$\eta=\operatorname{sgn}(r-q)$,
$\delta=|r-q|-b>0$
and
$|n\rangle=
\frac{|1\rangle-i\eta|2\rangle}{\sqrt2},
|f\rangle=
\frac{|1\rangle+i\eta|2\rangle}{\sqrt2}.
$
Their eigenvalues are $
\lambda_n=r-\eta b,
\lambda_f=r+\eta b,
$ where the label $n$ denotes the endpoint nearer to $q$.
Choose a Hamiltonian
\begin{equation}
\label{eq:direct-exchange-H}
H_{\mathrm{II}}
=
\Omega\left(
|n\rangle\langle3|+|3\rangle\langle n|
\right)
=
\frac{\Omega}{\sqrt2}
\begin{pmatrix}
0&0&1\\
0&0&-i\eta\\
1&i\eta&0
\end{pmatrix},
\end{equation}
the Hamiltonian can leave $|f\rangle$ invariant and exchange
$|n\rangle$ and $|3\rangle$ at $ T_{\mathrm{II}}=\frac{\pi}{2\Omega}$.

Consider the evolution subject to the Hamiltonian, we can get
\begin{equation}
\label{eq:direct-exchange-monotonicity}
\cI_F(\rho_t)
=
2b^2+\delta(2b+\delta)z-\frac12\delta^2z^2
\end{equation}
with $z=\sin^2(\Omega t)$. One can  \ {easily} find that the
imaginarity is nondecreasing throughout the interval
$0\le t\le T_{\mathrm{II}}$, with a strictly positive
net increase, even for the case $b=0$.
After the evolution, the final state reads
\begin{equation}
\label{eq:exchange-final}
\rho_*=
\begin{pmatrix}
\dfrac{\lambda_f+q}{2}
&-\dfrac{i\eta(\lambda_f-q)}2&0\\
\dfrac{i\eta(\lambda_f-q)}2
&\dfrac{\lambda_f+q}{2}&0\\
0&0&\lambda_n
\end{pmatrix},
\end{equation}
where $
\lambda_f=r+\operatorname{sgn}(r-q)b
$ and $
\lambda_n=
\begin{cases}
r-b,&q<r-b,\\[1mm]
r+b,&q>r+b.
\end{cases}
$. 
Its real and imaginary parts commute and the new interval is
$\left[
\min(q,r-b),\,
\max(q,r+b)
\right]$,
and the new singleton becomes $\lambda_n$.
Thus this operation pairs the exterior singleton with the
far endpoint of the original interval. The near endpoint
is released as the new singleton. The final imaginarity is
$
I_F(\rho_*)
=
\frac12\left(|r-q|+b\right)^2$,
which is the maximum for these three eigenvalues.

\textit{Operation III: combining two singletons.}
For two one-dimensional blocks, we can take
\begin{equation}
\rho_0=
\begin{pmatrix}s_1&0\\0&s_2\end{pmatrix},
H_{\mathrm{III}}
=
\Omega\begin{pmatrix}0&1\\1&0\end{pmatrix}.
\end{equation}
Then we have 
$\cI_F(\rho_t)
=
\frac12(s_1-s_2)^2\sin^2(2\Omega t)$.
At $T_{\mathrm{III}}=\frac{\pi}{4\Omega}$,
the state after the evolution is 
\begin{equation}
\rho_f(T_{III})=\begin{pmatrix}
\dfrac{s_1+s_2}{2}&-i\dfrac{|s_1-s_2|}{2}\\
i\dfrac{|s_1-s_2|}{2}&\dfrac{s_1+s_2}{2}
\end{pmatrix}.
\end{equation}
The evolution is monotone, and the endpoint is stationary.
If $s_1=s_2$, the two singletons may simply be regarded
as a zero-width block without any evolution. Thus, the two singletons are converted into a 2-dimensional block. 

Thus only finitely many subsequent operations are used, all intervals are pairwise nested and,
in odd dimension, the singleton lies inside every interval. That is,  the intervals are given by
$
(\lambda_1,\lambda_d),\,
(\lambda_2,\lambda_{d-1}),\,\cdots$.
In odd dimension, the remaining singleton is a median
eigenvalue.
Any required
real orthogonal changes of canonical form can also be
implemented in finite time without changing $\cI_F$. In other words, there always exists proper Hamiltonian driving the system to escape the stationary states.
To sum up, one can always find unitary operation to drive the system to monotonically increase the imaginarity to the maximum as Eq. (\ref{imgbound}).

\textit{A finite-time monotone path to zero imaginarity.-} Based on Eq. (\ref{eq:normal}), one can 
apply the decreasing Hamiltonian
\begin{equation}
H_-(\rho)
=
-h\frac{[R,X]}{\|[R,X]\|_F}
\end{equation}
until a stationary state is reached.
Similar to the proof of the monotonically increasing process, one can prove that the stationary state can be reached in  finite time. Bring this stationary state to the canonical form
Eq.~\eqref{eq:canonical-stationary}.

For the stationary state, we can remove the imaginary part of each block
$C(r,b)$ by choosing the Hamiltonian
\begin{equation}
H_{e}^{\mathrm{tot}}
=
\Omega\left(
\bigoplus_{k=1}^{p}\sigma_z
\right)
\oplus 0_q.
\end{equation}
The total imaginarity is then
\begin{equation}
\cI_F(t)
=
2\sum_{k=1}^{p}b_k^2\cos^2(2\Omega t),
\end{equation}
and vanishes exactly at $\pi/(4\Omega)$.
Thus the total path is nonincreasing and takes finite time.
$\hfill \square$

\textbf{Theorem 5.-} Given any state $\rho$ and a reasonable change of the imaginarity $\Delta\cI_F$, one can always find a unitary process such that the QSL bound (\ref{eq:tightQSL}) is attainable in finite time.

\textbf{Proof.} Theorem 4 exhibits that there exists a monotone unitary process such that the state $\rho$ evolves to the final state with allowable imaginarity in   {a} finite time interval. This means that our proposed QSL bound Eq. (\ref{eq:tightQSL}) is attainable. $\hfill\square$

\section{Examples}

In order to give an intuitive illustration of our attainable imaginarity QSL, we consider a two-qubit evolution. For simplicity, let the initial state be
\begin{equation}
\rho_0=\frac45|0\rangle\langle0|\otimes\tau_0
+\frac15|1\rangle\langle1|\otimes\tau_1,
\end{equation}
where the normalized  qubit states are
\begin{equation}
\tau_0=\frac12\left[I_2-\frac{\sqrt3}{8}\sigma_x+\frac18\sigma_y\right],
\tau_1=\frac12\left[I_2+\frac12\sigma_y\right]
\end{equation}
with $\sigma_i$ the corresponding Pauli matrices, and the spectrum is given by
\begin{equation}\label{eq:spectrum}
(\lambda_1,\lambda_2,\lambda_3,\lambda_4)
=\left(\frac12,\frac3{10},\frac3{20},\frac1{20}\right).
\end{equation}
A simple algebra can show that $\cI_F(\rho_0)=0.01$ and the largest imaginarity under arbitrary unitary operations is $
\cI_F^{\max}=0.1125
$.

The pure dephasing dynamics is defined by 
\begin{equation}
\dot\rho_{\mathrm D}=\frac\gamma2\left[(I_2\otimes\sigma_z)\rho_{\mathrm D}(I_2\otimes\sigma_z)-\rho_{\mathrm D}\right],
\end{equation} where $\gamma$ denotes the local dephasing rate of the second qubit and the subscript 'D' means the dephasing process. At $t=1$, $\cI_F=e^{-2}/100\simeq0.001353352832$. The complete dephasing is approached asymptotically, not reached at $t=1$. In Fig. 1 (a), one can find that the QSL time is the same as the actual evolution time, which means the dynamics saturates our QSL inequality. Simultaneously, the evolution of the imaginarity is plotted in Fig. 1 (b).

For the unitary dynamics with the increasing imaginarity, we choose the Hamiltonian as
\begin{equation}\label{eq:up-H1}
H_+(t)=|0\rangle\langle0|\otimes\frac{\dot\phi_+(t)}2\sigma_z
\end{equation}
with $
\dot\phi_+(t)
=-25\pi t/2(1-5t/2)$. The imaginarity will increase monotonically for $t\in[0,0.4]$.
At $t=0.4$, the stationary state is reached with the two-block canonical form $
\bar{\rho}_{+}=C(0.4,0.1)\oplus C(0.1,0.05)$, and $\cI_F(\bar{\rho}_+)=0.025$. Its eigenvalue intervals are $[0.3,0.5]$ and $[0.05,0.15]$, which are not nested.
To escape from the stationary state, for $t\in[0.4,1]$ we choose $H_+=\dot{\theta}G$ with $
G=
\begin{pmatrix}0&I_2\\I_2&0\end{pmatrix}$ and $
\dot\theta(t)
=\frac{125\pi}{18}(t-0.4)(1-t)$. Thus we have 
$
\cI_F(\rho_+(t))
=0.025+0.0875\sin^2(2\theta(t))$, which shows that $\cI_F(\rho_+(t))$ monotonically increases to $0.1125$ at $t=1$. The attainability is illustrated in Fig. 1 (a) and the evolution of the imaginarity is plotted in Fig. 1 (b).

For the unitary dynamics with the decreasing imaginarity, we choose the Hamiltonian
\begin{equation}\label{eq:down-H1}
H_-(t)=|0\rangle\langle0|\otimes\frac{\dot\phi_-(t)}2\sigma_z
\end{equation}
 with $\dot\phi_-(t)=\frac{125\pi}{8}t(0.4-t)$ for $t\in[0,0.4]$. The system reaches its stationary state at $t=0.4$. At this moment, the state becomes \begin{equation}\label{eq:down-stationary}
\bar{\rho}_{-}=\begin{pmatrix}0.4&-0.1\\-0.1&0.4\end{pmatrix}\oplus C(0.1,0.05),
\end{equation}
and the imaginarity is $0.005$. The first block can be orthogonally diagonalized into the real singletons $0.5$ and $0.3$.
To escape from the stationary state, for $t\in[0.4,1]$ we choose $H_-(t)=\left\vert 1\right\rangle\left\langle 1\right\vert \otimes \frac{\dot{\psi}(t)}{2}\sigma_z$ with $\dot\psi(t)
=\frac{125\pi}{9}(t-0.4)(1-t)$.
Thus the imaginarity monotonically decreases to $0$ at $t=1$ and the state becomes
\begin{equation}
\rho_-(1)=\begin{pmatrix}0.4&-0.1\\-0.1&0.4\end{pmatrix}
\oplus\begin{pmatrix}0.1&-0.05\\-0.05&0.1\end{pmatrix}
\end{equation}
The numerical illustration is given in Fig. 1.
\ {The imaginarity decays along the geodesic in both the pure dephasing dynamics and the unitary decreasing process, as shown Fig. 1 (b).  However, one can find that the imaginarity cannot strictly become zero in the dephasing dynamics, and the unitary dynamics could produce stationary state during the imaginarity decay process. }

\begin{figure}[htbp]
\centering
\includegraphics[width=0.9\textwidth]{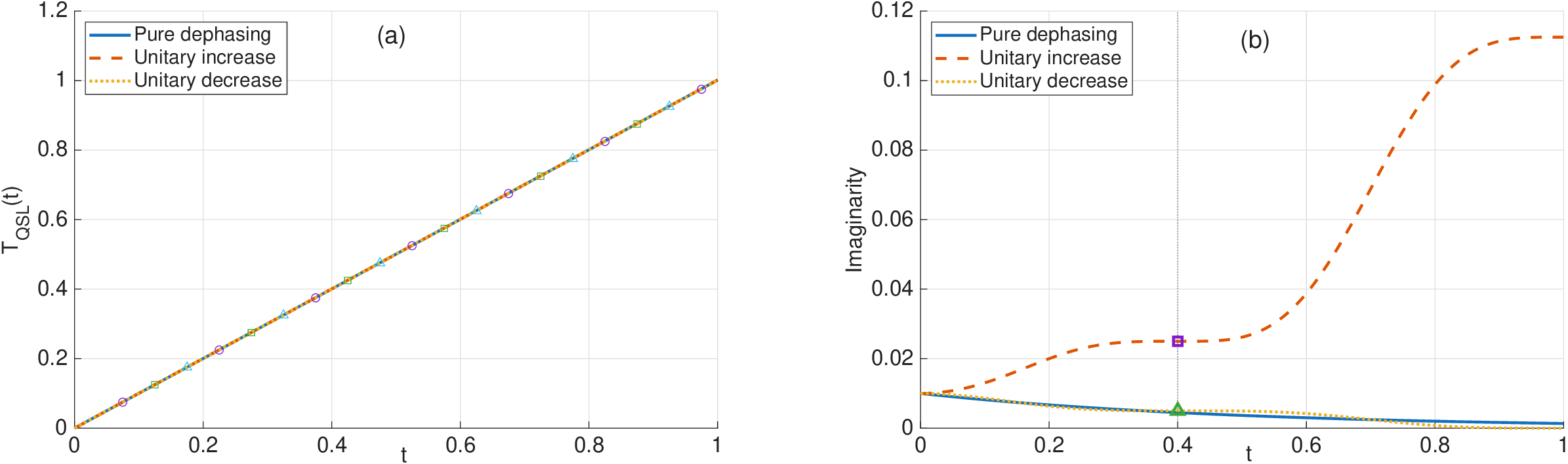}
\caption{(a) The QSL time $T_{QSL}(t)$ versus the actual evolution time $t$. (b) Imaginarity changes with the evolution time $t$. The vertical line indicates the time $(0.4)$ of the stationary states. The different lines correspond to three dynamics: pure dephasing, unitary increasing, and unitary decreasing processes.}
\label{num_fig}
\end{figure}

\section{Conclusion and discussion}
\label{sec:conclusion}

In this work, we have established an attainable quantum speed limit governing the dynamical variation of Frobenius-norm quantum imaginarity for arbitrary finite-dimensional quantum states. Beyond the conventional results that merely  {provide} formal lower bounds on evolution time, our main contribution lies in the constructive proof of attainability. That is, for any initial state, we can explicitly design finite-time unitary trajectories that monotonically tune imaginarity to any unitarily admissible value, including its maximal unitary-allowed value and zero. We further identified pure-dephasing dynamics as a physically relevant non-unitary dynamics along which imaginarity  { be asymptotically    erased} to zero. We verify exact saturation of our speed-limit bound by an explicit unitary two-qubit  example and the pure-dephasing process.  {Significantly}, our examples demonstrate  \ {how} to escape intermediate stationary states before reaching the target extremal imaginarity, showing that saturation does not require monotonic optimization at every intermediate instant. These findings settle the attainability problem for this resource-based QSL over arbitrary finite-dimensional inputs, and solidify Frobenius-norm imaginarity as a tractable quantity for studying the speed of resource generation and erasure.

Our results open several directions for further investigation. First, the present analysis is built upon the Frobenius-norm imaginarity, which isn't a perfect measure in the sense of resource theory. It would be worthwhile to examine whether analogous attainable speed limits can be gotten for other imaginarity measures, such as the robustness of imaginarity, the relative-entropy-based imaginarity or other operational versions. Different choices of imaginarity measures may induce distinct state-space geometries, which could substantially change the set of admissible saturating trajectories. Second, we focus here on unitary and pure-dephasing non-unitary dynamics. It remains unclear whether the geodesic construction  can be generalized to arbitrary CPTP maps, or   {generic dissipative evolutions}. Third, it would be interesting to explore the speed limits for other quantum resources, and to design QIP tasks where imaginarity becomes the relevant limiting resource.
Finally, the saturation can also be considered in the sense whether there exist a corresponding dynamics to saturate the QSL bound for any given pairs of   {states.}

\emph{Acknowledgments.}---This work was supported by the National Natural Science
Foundation of China under Grant No.~12575009. 

\emph{Data availability.}---The data and code that support the findings of this paper are available from the corresponding author upon reasonable request.

\bibliography{reference}

\end{document}